\documentclass[
pra,
twocolumn,
preprintnumbers,
amsmath,amssymb,
superscriptaddress,
letterpaper,
longbibliography
]{revtex4-2}

\usepackage{color}
\usepackage{graphicx}
\usepackage[utf8]{inputenc}
\usepackage{array} 
\usepackage{amsxtra}
\usepackage{amstext}
\usepackage{amsthm} 
\usepackage{latexsym}
\usepackage{IEEEtrantools} 
\usepackage{verbatim} 
\usepackage{bm} 
\usepackage{hyperref} 
\usepackage{xfrac} 
\usepackage{siunitx}
\usepackage{upgreek}
\usepackage{enumitem}

\begin{document}

\title{Nonlinearity Enables Non-Abelian Spectral Braids\\in Non-Hermitian Two-Mode Systems}

\author{Jan Wingenbach}
\affiliation{Department of Physics and Center for Optoelectronics and Photonics Paderborn (CeOPP), Paderborn University, 33098 Paderborn, Germany}
\affiliation{Institute for Photonic Quantum Systems (PhoQS), Paderborn University, 33098 Paderborn, Germany}

\author{Mariusz Drong}
\affiliation{Semiconductor Optoelectronic Devices, Paderborn University, Paderborn, Germany}

\author{Niels Konrad Hentschel}
\affiliation{Department of Physics and Center for Optoelectronics and Photonics Paderborn (CeOPP), Paderborn University, 33098 Paderborn, Germany}

\author{Nils C. Gerhardt}
\affiliation{Semiconductor Optoelectronic Devices, Paderborn University, Paderborn, Germany}

\author{Stefan Schumacher}
\affiliation{Department of Physics and Center for Optoelectronics and Photonics Paderborn (CeOPP), Paderborn University, 33098 Paderborn, Germany}
\affiliation{Institute for Photonic Quantum Systems (PhoQS), Paderborn University, 33098 Paderborn, Germany}
\affiliation{Wyant College of Optical Sciences, University of Arizona, Tucson, AZ 85721}
\date{\today}

\begin{abstract}

Non-Abelian spectral braiding requires at least three complex-eigenvalue strands and is therefore inaccessible to linear two-mode systems. We show that nonlinear self-consistency overcomes this restriction: four stationary spectral branches of a two-component system support noncommuting pure braids without net branch permutation. The mechanism relies on isolated spectral coincidences between distinct nonlinear stationary states. Furthermore, we demonstrate that branch-permuting operations can redirect spectral winding between stationary branches, enlarging the accessible pure-braid subgroup while restoring the original branch configuration. We establish these mechanisms in a minimal two-mode model and demonstrate non-Abelian pure braiding in a spin-polarized laser model. Our results identify nonlinear solution multiplicity and spectral connectivity as resources for engineering topological operations beyond the mode-count restrictions of linear systems.

\end{abstract}

\maketitle
{\bf Introduction -} 
Complex spectra of non-Hermitian systems exhibit rich topological structures under cyclic variation of control parameters~\cite{RevModPhys.93.015005,qbr7-dpdr}. The resulting eigenvalue trajectories may form spectral braids~\cite{Artin1947}, which capture topological information beyond instantaneous spectra, including the composition of complex-energy trajectories under successive parameter cycles~\cite{PhysRevB.101.205417,HuZhao2021,Wang2021,PhysRevB.103.155129,ding2022non,PhysRevB.109.L041102,franke2026braided}. Their experimental realization has opened routes to controlling complex-band topology in photonic platforms~\cite{Wang2021}, resolving the order of operations around multiple non-Hermitian degeneracies~\cite{Patil2022,Guria2024}, and manipulating laser modes on a chip~\cite{Mao2026}. Exceptional points, where eigenvalues and eigenvectors coalesce, provide a familiar route to spectral braiding through branch permutations~\cite{PhysRevLett.120.146402, Zhong2018, wingenbach2024manipulating, PhysRevResearch.7.023132, bai2026recent}. 

Non-Abelian spectral braiding describes inequivalent complex-eigenvalue trajectories under different orderings of parameter cycles, $AB\neq BA$, as demonstrated in multimode non-Hermitian systems~\cite{pap2018non,Patil2022,bid2026non}. Related non-Abelian phenomena include operations in reconfigurable photonic platforms~\cite{sun2025reconfigurable, song2025shortcuts}, sequence-dependent optical transport through geometric-phase transformations~\cite{Zhang2022}, and nodal braiding in metamaterials~\cite{Qiu2023}.

\begin{figure}[tb]
    \includegraphics[width=0.5\textwidth]{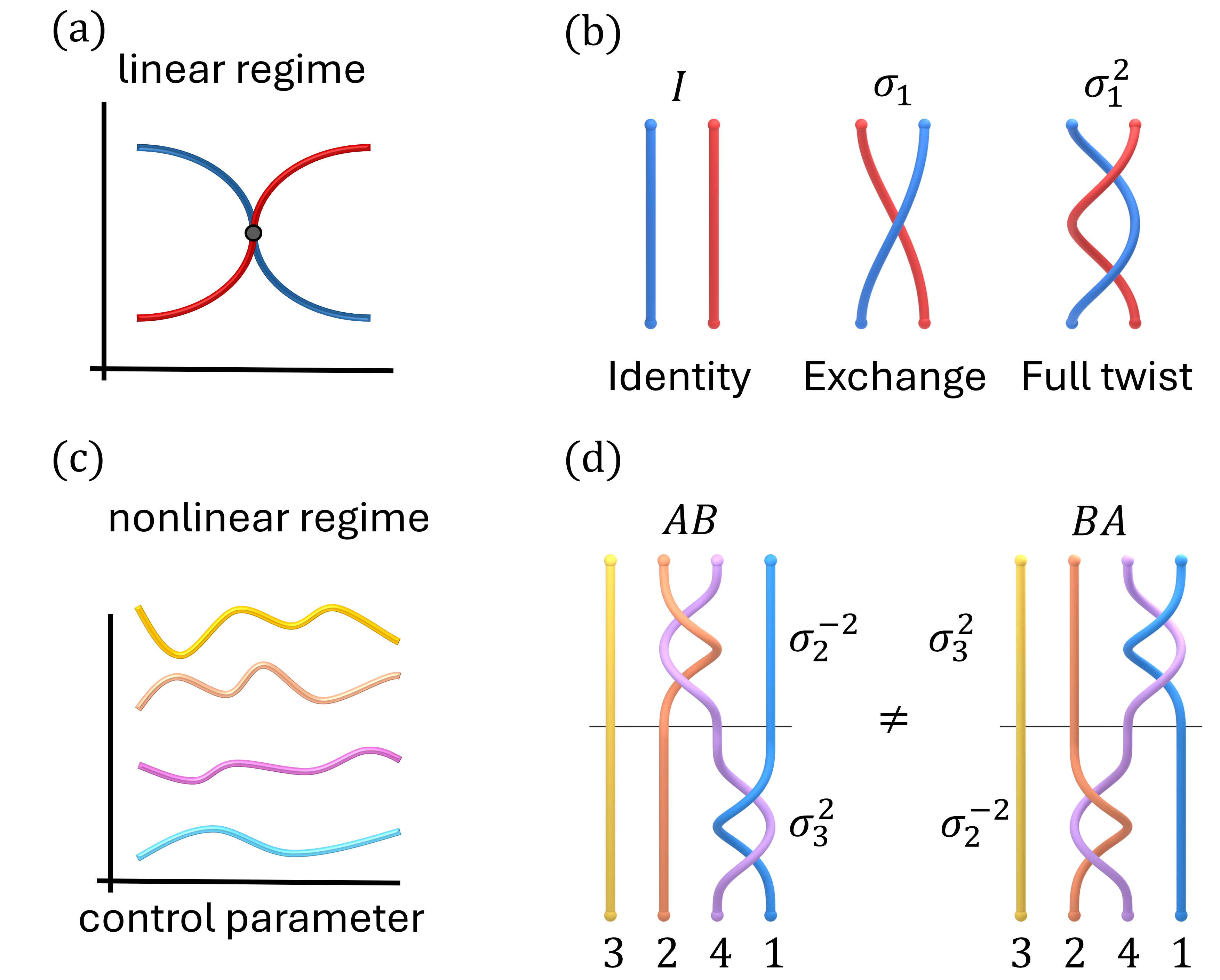}
    \caption{\textbf{From linear two-mode spectra to nonlinear non-Abelian braiding.} (a) Two eigenvalue branches of a linear non-Hermitian system. (b) Two-strand braid operations generated by $\sigma_1$, belonging to the Abelian group $B_2\cong\mathbb{Z}$. (c) Nonlinear self-consistency allows the number of distinct stationary spectral branches to exceed the dimensionality of the linear eigenvalue problem. (d) Overlapping pure-braid operations involving four nonlinear spectral strands yield noncommuting compositions, $AB\neq BA$. Each strand returns to its initial position but the braids are topologically distinct.
    }
    \label{figure1}
\end{figure}

In linear systems, the number of spectral strands is fixed by the dimension of the eigenvalue problem. A linear two-mode system supports only two eigenvalue branches [Fig.~\ref{figure1}(a)], whose trajectories form two-strand braids, generated by the elementary exchange $\sigma_1$ [Fig.~\ref{figure1}(b)]. Since all such operations commute, the two-strand braid group $B_2\cong\mathbb{Z}$ is Abelian~\cite{Wang2021}. Non-Abelian braiding requires at least three spectral strands and, in linear systems, is therefore conventionally pursued by introducing additional modes~\cite{HuZhao2021,PhysRevLett.130.157201,Guria2024}. 

Nonlinear self-consistency removes the direct correspondence between the number of physical modes and the number of spectral branches. When an effective operator depends on its own eigenstate, for example a two-mode system can admit multiple distinct stationary eigenstates at fixed control parameters~\cite{boyd2019nonlinear, wong2025nonlinear}. For example, in our case four stationary spectral branches exist for an underlying state space of dimension two [Fig.~\ref{figure1}(c)]. These four branches correspond to distinct self-consistent solutions rather than eigenvalues of a higher-dimensional linear Hamiltonian~\cite{konotop2016nonlinear}.

As previously discussed, a nonlinear dimer can support more stationary branches than field components~\cite{GraefeLiverani2013}, and encircling exceptional points can permute branches of an analytically continued nonlinear spectrum~\cite{DastEtAl2013}. Here we show that loops around transverse spectral coincidences between distinct, regular stationary states in a two-component system generate noncommuting pure braids, with every branch returning to its initial label. We construct two closed control protocols, $A$ and $B$, that wind overlapping pairs of the four stationary spectral branches and satisfy $AB\ne BA$ [Fig.~\ref{figure1}(d)]. The resulting operations generate a non-Abelian free subgroup of the four-strand braid group, $F_2\subset P_4\subset B_4$. \textcolor{red}{} We note that this mechanism does not require exceptional-point-mediated permutations or coalescence of the corresponding stationary states as in~\cite{PhysRevLett.120.146402, Zhong2018}. Rather, the demonstrated noncommuting pure braids require multiple regular stationary spectral branches with suitable connectivity of complex-eigenvalue trajectories. Our minimal nonlinear two-mode model is informed by our previous work in which a linear EP acts as the organizing center of the surrounding nonlinear stationary solution space topology~\cite{Kwong2026,10.1021/acsphotonics.5c02049}, however, the braiding mechanism does not require the presence of a nearby EP. 

In addition to a minimal model, we demonstrate the non-Abelian braiding mechanism in a spin-polarized vertical-cavity surface-emitting laser (spin-VCSEL) model with coupled optical-field and carrier dynamics in the gain regime. \textcolor{black}{While the polarization dynamics of conventional VCSELs is already governed by two spin-resolved carrier reservoirs coupled to the circularly polarized field components \cite{PhysRevA.52.1728}, spin-VCSELs are additionally pumped with spin-polarized carriers, which breaks the symmetry between the reservoirs and imposes an externally tunable gain asymmetry \cite{Zutic2020}. Together with the birefringence-induced coupling of the field components, this enables direct polarization control and ultrafast polarization dynamics with oscillation frequencies exceeding 200 GHz, decoupled from the carrier–photon relaxation dynamics that limit conventional lasers \cite{Lindemann2019}. This makes spin-VCSELs promising candidates for ultrafast laser applications and, since their intrinsically nonlinear and non-Hermitian dynamics can be controlled by anisotropies and spin injection, an ideal platform for studying and controlling nonlinear non-Hermitian phenomena \cite{drong2023spin}}. 

Reaching beyond specific implementations, quite generally, our results identify nonlinear solution multiplicity and spectral connectivity as resources for topological design beyond the mode-count restrictions of linear systems. The two-mode construction demonstrated here suggests a broader principle and engineering self-consistent stationary solution spaces may enable richer spectral topologies also in higher-dimensional systems.

{\bf Nonlinear two-mode model -} Consider the normalized two-component system $\psi=(\psi_1,\psi_2)^T=(1,r)^T/\sqrt{1+|r|^2}$ with $r={\psi_2}/{\psi_1}$ and the nonlinear eigenvalue problem
\begin{equation}
H(\psi(r);\lambda)\psi(r)=E\psi(r),
\qquad
H=
\begin{pmatrix}
a & b\\
c & -a
\end{pmatrix},
\label{eq:H}
\end{equation}
where $a = \delta+\alpha S_z+i\gamma$, $b = \beta+\lambda S_+$, and $c = \beta+q\lambda^* S_-$, with
\begin{equation}
S_z=|\psi_1|^2-|\psi_2|^2=\frac{1-|r|^2}{1+|r|^2}\,, \end{equation}
\begin{equation}
S_+=2\psi_1^\ast\psi_2=\frac{2r}{1+|r|^2}\,, \qquad
S_-=S_+^*\,.
\end{equation}
Here $\alpha,\beta,\delta,\gamma\in\mathbb{R}$,
while $\lambda,q\in\mathbb{C}$. The diagonal nonlinearity is of Kerr type as in Ref.~\cite{Kwong2026}, the off-diagonal nonlinearities extend the model and act on the field components as $S_+\psi_2=2\psi_1^*\psi_2^2$ and $S_-\psi_1=2\psi_2^*\psi_1^2$; these have the  structure of phase-sensitive four-wave mixing for normalized fields. The parameter $\lambda$ controls the nonlinear intermode coupling. The role of the coupling asymmetry follows from the normalized
eigenstate identity $E=\psi^\dagger H(\psi)\psi$, which gives
\begin{equation}
\begin{aligned}
E={}&\delta S_z+\alpha S_z^2+i\gamma S_z+\beta S_x\\
&+\frac{1}{2}\left(\lambda S_+^2
+q\lambda^*S_-^2\right),
\end{aligned}
\label{eq:spectral_coupling_asymmetry}
\end{equation}
where $S_x=\operatorname{Re}S_+$. For conjugate nonlinear coupling, $q=1$, the off-diagonal contribution is real and hence $\operatorname{Im}E=\gamma S_z$. Choosing $q\neq1$ relaxes this constraint on the spectral map; the parameters used below realize two isolated transverse spectral coincidences. The specific forms of nonlinearity and nonlinear coupling are chosen as minimal illustrative realization; the demonstrated braiding mechanism is not restricted to these particular forms. The emergence of non-Abelian pure spectral braids is not restricted to the strongly asymmetric coupling regime $(|q|\ll 1)$. By adjusting the remaining model parameters, noncommuting braids can also be realized for substantially larger values of $|q|$, including values approaching unity. We note that increasing $|q|$ can, however, modify the nonlinear stationary-state structure and introduce additional solutions in parts of the control-parameter plane. Consequently, the number of spectral branches need not remain constant along arbitrary parameter loops, and the identification of a common, regular set of branches requires additional care.

Eliminating the eigenvalue from Eq.~\eqref{eq:H} yields the nonlinear self-consistency condition
\begin{equation}
F(r,r^*;\lambda,\lambda^*)
=c-2ar-br^2=0,
\label{eq:F}
\end{equation}
with the corresponding complex eigenvalue 
\begin{equation}
E=a+br.
\label{eq:E}
\end{equation}
Although $H$ acts on only two components, the nonlinear equation~\eqref{eq:F} can admit more than two isolated stationary solutions at fixed $\lambda$. In particular, the model supports a four-solution regime associated with nonlinear self-consistency~\cite{Kwong2026}. Each regular solution defines a locally continuous complex spectral branch $E_j(\lambda)$, $j=1,\ldots,4$.

\begin{figure}
    \centering
    \includegraphics[width=0.5\textwidth]{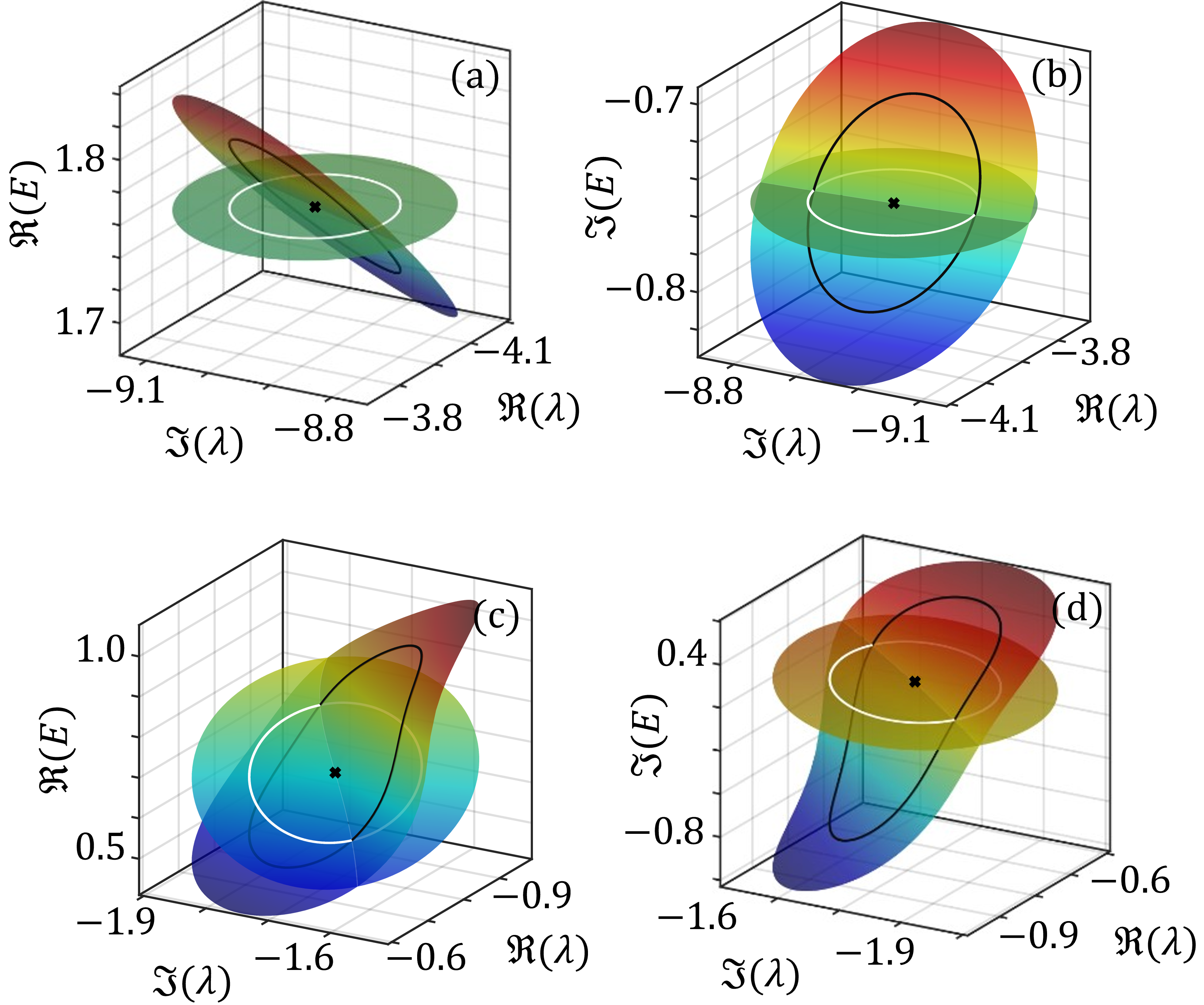}
    \caption{\textbf{Nonlinear spectral geometry near two isolated eigenvalue coincidences.} Real and imaginary parts of the complex-eigenvalue surfaces of the nonlinear two-mode model. (a,b) Spectral sheets $(1,4)$ near puncture $\lambda_A$. (c,d) Spectral sheets $(2,4)$ near puncture $\lambda_B$. Black and white contours trace the participating branches along closed control-parameter loops; crosses mark the spectral punctures. The two coincidences provide distinct spectral winding channels involving a common branch.}
    \label{fig:surface}
\end{figure}

For the parameters specified in~\cite{parameters_2mode}, we identify two isolated coincidences of stationary complex eigenvalues at $\lambda_A$ and $\lambda_B$, involving sheets $(1,4)$ and $(2,4)$, respectively. Figure~\ref{fig:surface} shows the corresponding real and imaginary spectral surfaces. At each coincidence, the participating complex eigenvalues become equal, while their underlying nonlinear stationary states remain distinct and regular, as verified in Appendices~\ref{append:A} and \ref{append:B}. These spectral coincidences are therefore not exceptional points of the nonlinear stationary problem. Closed control loops around them generate distinct spectral winding channels sharing branch $4$, providing the ingredients for the noncommuting four-strand braids constructed below.

The spectral coincidences act as topological punctures of the control-parameter space: although the underlying nonlinear stationary states remain distinct and regular, their complex eigenvalues coincide at isolated parameter values. Consequently, control loops enclosing these punctures cannot be contracted without closing a spectral gap, whereas contractible loops in the nondegenerate region generate trivial braids.

\begin{figure}
    \centering
    \includegraphics[width=0.5\textwidth]{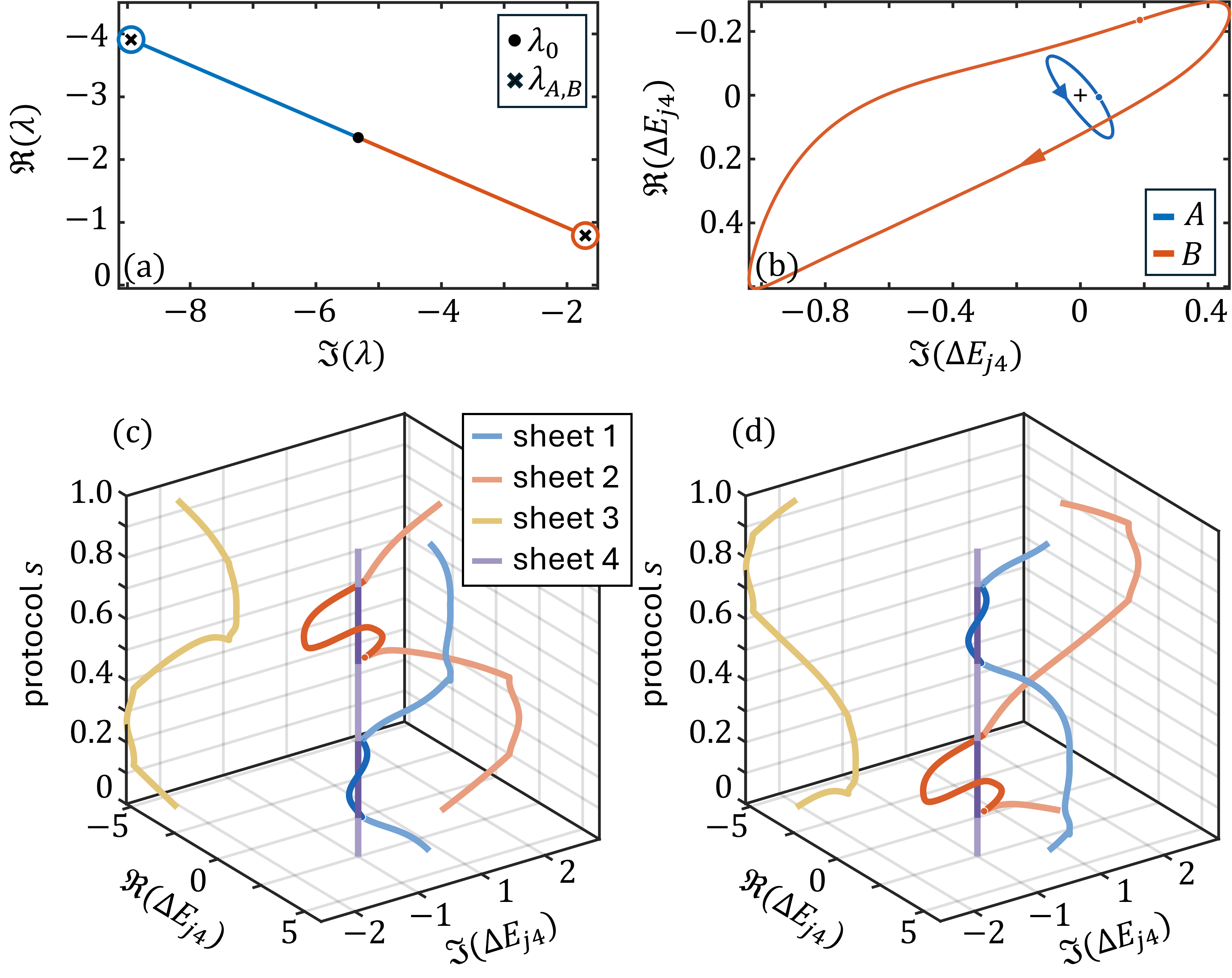}
    \caption{\textbf{Non-Abelian spectral braiding of four nonlinear stationary branches.} (a) Common-base control loops $A$ and $B$ surrounding distinct spectral coincidences in the complex control-parameter plane. (b) Oriented complex-eigenvalue-gap trajectories with windings $w_{14}(A)=+1$ and $w_{24}(B)=-1$, relative to the common strand $4$ ("+"). (c,d) Four continuously tracked spectral strands under the successive protocols $AB$ and $BA$, respectively, shown relative to reference sheet $4$. The corresponding braid words, $AB=\sigma_3^{2}\sigma_2^{-2}$ and $BA=\sigma_2^{-2}\sigma_3^{2}$, are inequivalent. Each elementary loop defines a nontrivial pure braid: all branches return to their initial labels despite nonzero spectral winding.}
    \label{fig:braids}
\end{figure}

{\bf Pure braids and non-commutativity -}
To characterize the spectral topology, we construct two lollipop-shaped loops $A$ and $B$ in the complex $\lambda$ plane, based at the common regular point $\lambda_0=(\lambda_A+\lambda_B)/2$. Their circular segments enclose the spectral coincidences $\lambda_A$ and $\lambda_B$, respectively, while the connecting stems ensure that both operations act on the same four labeled spectral branches [Fig.~\ref{fig:braids}(a)]. The $\lambda$-values traced on the lollipop form the braiding protocol $s$.

We continuously track the four nonlinear stationary solutions of Eq.~\eqref{eq:F} along each loop in counterclockwise direction, preserving their identities through the state coordinate $r$ rather than sorting their instantaneous complex eigenvalues. To exclude fold- or cusp-induced branch switching along the control paths, we verify that the stationary-state Jacobian remains nonsingular on all four continued branches throughout both loops. Together with the finite separation of the nonlinear eigenstates at the spectral coincidences, this establishes that the observed winding arises from distinct, regular stationary branches rather than singular state coalescence (Appendices~\ref{append:A} and~\ref{append:B}).

For two branches $j$ and $k$, we define the oriented spectral-gap winding 
\begin{equation}
w_{jk}(\Gamma)=
\frac{1}{2\pi}
\oint_\Gamma d\arg[E_j(\lambda)-E_k(\lambda)]\,.
\label{eq:winding}
\end{equation}

The loops yield $w_{14}(A)=+1$ and $w_{24}(B)=-1$, as illustrated by the gap trajectories in Fig.~\ref{fig:braids}(b). Independently of stationary-state coalescence, these results can be validated by characterization of the local spectral crossing using the energy-gap Jacobian (Appendix~\ref{append:C}).

All four branches return to their initial labels after each complete loop. The elementary operations are therefore pure braids, even though their pairwise winding numbers are nonzero. Crucially, the absence of a net permutation does not eliminate the topological information carried by the paths. As demonstrated below, these pure-braid operations retain a non-Abelian composition law that cannot be inferred from their endpoint configurations.

For a fixed generic projection of the complex-energy plane and a common initial strand ordering, the elementary operations are represented by the extracted Artin words
\begin{equation}
A=\sigma_3^{2},\qquad B=\sigma_2^{-2}.
\label{eq:words}
\end{equation}
Here $\sigma_i$ denotes an elementary crossing of adjacent positions in the projected strand ordering, rather than an exchange of physical sheet labels. The two operations do not commute:
\begin{equation}
AB=\sigma_3^{2}\sigma_2^{-2}
\neq
\sigma_2^{-2}\sigma_3^{2}=BA.
\label{eq:noncommute}
\end{equation}
Their inequivalence is reflected in the four-strand complex spectral worldlines of the successive protocols [Fig.~\ref{fig:braids}(c,d)] and confirmed by an explicit braid-group representation (Appendix~\ref{append:D}); it concerns based braids with fixed endpoint configurations, rather than inequivalent braid closures. The operations belong to the pure braid group $P_4\subset B_4$ and generate a non-Abelian free subgroup, demonstrating that two physical modes can support noncommuting spectral braids through nonlinear solution multiplicity. 

The extracted Artin words are unchanged upon refinement of the path discretization and variation of the loop radius, confirming that the identified braid operations are robust against the specific numerical choices. Reversing either loop replaces its braid by the inverse and reverses the associated pairwise winding numbers, without removing the non-commutativity. Moreover, $AB$ and $BA$ have identical pairwise winding numbers despite representing distinct braid-group elements. Their order dependence is therefore invisible to Abelian winding invariants and requires information beyond pairwise winding numbers: the associated topological information is accessible through the spectral evolution rather than through a final-state permutation. The non-Abelianity demonstrated here concerns based spectral trajectories and does not imply non-Abelian state holonomy or order-dependent final stationary states.

{\bf Permutation-assisted pure braiding -} Having established noncommuting pure braids, we now demonstrate how branch-permuting operations can be exploited to enlarge the accessible pure-braid subgroup. At the same model parameters and common base point, we identify a third closed control loop $C$ with extracted Artin word
\[
C=\sigma_1,
\]
which exchanges branches 2 and 3 while fixing branches 1 and 4 (Appendix D). Unlike $A$ and $B$, this operation is a non-pure braid. Combining $C$ with the inverse of $B$ and subsequently reversing $C$ yields the composite operation
\[
CB^{-1}C^{-1}=\sigma_1\sigma_2^2\sigma_1^{-1}.
\]
Although this operation involves intermediate branch permutations, all four stationary branches return to their initial labels. Direct numerical continuation yields
\[
w_{34}(CB^{-1}C^{-1})=+1,
\]
with all other pairwise windings vanishing. Since pairwise windings are additive under composition of pure braids, every element of the original subgroup $\langle A,B\rangle$ has $w_{34}=0$. Consequently,
\[
CB^{-1}C^{-1}\notin\langle A,B\rangle.
\]
The branch-permuting operation therefore provides access to a new pure-braid generator. This establishes that nonlinear stationary-state connectivity can be exploited not only to realize non-Abelian spectral braiding but also to engineer additional topological operations through controlled branch permutations.

{\bf Non-Abelian braiding in a spin-VCSEL laser model -} To extend our analysis beyond the stationary eigenvalue model, as a first example we consider a dynamical spin vertical-cavity surface-emitting laser (spin-VCSEL) model with coupled optical-field and carrier dynamics. While spectral braiding characterizes the stationary nonlinear eigenvalue structure independently of dynamical stability, the actual traversal of the corresponding branches depends on the system dynamics and available control. We therefore investigate both the non-Abelian stationary spectral braids and their dynamical accessibility, including branch stability control. Our model builds on the spin-flip-model framework~\cite{PhysRevA.52.1728,drong2021spin}. The intracavity field $\mathbf A=(A_+,A_-)^T$ comprises two circularly polarized components coupled to the total carrier population $N$ and spin imbalance $m$. Its dynamics are described by
\begin{equation}
\dot{\mathbf A}=\kappa
\left[
H_{\rm opt}
-\eta(I-I_*)\mathbb I
-k_{\mathrm{pol}}P_\perp(t)
\right]\mathbf A,
\label{eq:vcsel_field}
\end{equation}
where $I=|A_+|^2+|A_-|^2$, and $H_{\rm opt}=\begin{pmatrix}d_+&B\\C&d_-\end{pmatrix},$ and
\begin{equation}
\begin{split}
d_\pm&=(1-i\alpha_H)[G_0(N\pm m)-1],\\
B&=(1-i\alpha_H)[g_0N+2\chi_+A_+^*A_-]
-(\gamma+\zeta),\\
C&=(1-i\alpha_H)[g_0N+2\chi_-A_-^*A_+]
-(\gamma+\zeta).
\end{split}
\label{eq:vcsel_coeff}
\end{equation}
The unit-less gain coefficients $G_0=(1+D^2)^{-1}$ and $g_0=2D/(1+D^2)$ describe the linear gain anisotropy, with $D$ being the band mixing coefficient and $\alpha_H$ is the linewidth-enhancement factor. The real and imaginary components of $\gamma, \zeta\in\mathbb C$ parameterize dissipative and reactive inter-polarization coupling, respectively. While $\gamma$ represents the static anisotropy of the passive cavity, here $\zeta$ dynamically controls the optical coupling. In the corresponding circular-polarization basis, $\gamma+\zeta=\gamma_a+i\gamma_p$ represents linear dichroism $\gamma_a$ and birefringence rate $\gamma_p$. We treat these as independently variable effective controls defining a two-real-dimensional parameter plane. The field equation is written with the cavity field-decay rate $\kappa$ explicitly restored; all numerical calculations use the dimensionless time $\tau=\kappa t$, so that the corresponding evolution equations have $\kappa=1$. \textcolor{black}{An experimental implementation would require two controls providing locally independent tuning of effective linear dichroism and birefringence over the range of the prescribed loops.} Extending the model in Refs.~\cite{PhysRevA.52.1728,drong2021spin}, the coefficients $\chi_\pm$ are phenomenological phase-sensitive nonlinear polarization couplings contributing $2(1-i\alpha_H)\chi_\pm A_\pm^*A_\mp^2$ to the field equations. As shown in Appendix~\ref{append:nonlinearity_chi}, such nonlinearity naturally appears in spin-flip model with linear gain anisotropy. Its relative strength could be, in principle, engineered by implementing polarization sensitive saturable absorber to partially compensate for phase-independent nonlinearities. Alternatively, such a coupling structure can arise from carrier-momentum-dependent gain saturation combined with crystalline anisotropy; eliminating the momentum-alignment reservoirs introduced by Hendriks et al.~\cite{Hendriks1999} motivates a phase-sensitive four-wave-mixing polarization term together with cross-saturation~\cite{vanExter1998}. This provides a material motivation for the nonlinear structure, not a quantitative prediction for a particular quantum-well device structure.

The scalar term $-\eta(I-I_*)\mathbb I$ provides intensity restoration towards target intensity $I_*$, which can be practically implemented using carrier injection feedback loop. The transverse polarization-control term $-k_{\mathrm{pol}}P_\perp(t)$ is introduced below to enable dynamical traversal of otherwise unstable stationary branches, as discussed in Appendix~\ref{append:spin_dynamics}. The carrier populations obey
\begin{equation}
\begin{split}
\dot N={}&-\gamma_c\big[
(N-N_0)+(G_0I+g_0I_{\rm int})N
+G_0\Delta I\,m\big],\\
\dot m={}&-\gamma_s m+\gamma_cP_JN_0\\
&-\gamma_c\big[
(G_0I+g_0I_{\rm int})m
+G_0\Delta I\,N\big],
\end{split}
\label{eq:carriers}
\end{equation}
where $\Delta I=|A_+|^2-|A_-|^2$, $I_{\rm int}=2\Re(A_+^*A_-)$, $\gamma_c$ and $\gamma_s$ stand for carrier decay rate and spin-flip rate, respectively. The total carrier injection is parametrized by unsaturated carrier density $N_0$ and $P_J$ denotes the injected spin polarization.

We seek rotating-wave solutions $\mathbf A(t)=\mathbf a e^{i\omega t}$ with stationary carrier populations. Eliminating $N$ and $m$ using the stationary rate equations yields a self-consistent problem for the polarization ratio $r=a_-/a_+$ and intensity $I$. The stationary polarization condition is
\begin{equation}
F_{\rm VCSEL}=C+(d_--d_+)r-Br^2=0,
\label{eq:vcsel_F}
\end{equation}
supplemented by the intensity balance
\begin{equation}
\Re(d_++Br)=\eta(I-I_*).
\label{eq:vcsel_I}
\end{equation}
We define $E=d_++Br$ as the self-consistent complex eigenvalue of $H_{\rm opt}$ before scalar intensity restoration. Accordingly, $\Re E=\eta(I-I_*)$ gives the stationary gain balance, while $\omega=\kappa\Im E$ is the rotating-wave frequency. The spectral braids are formed by the complex stationary branches $E_j(\zeta)$, rather than by the purely imaginary rotating-wave exponents $i\omega_j$.

For the parameters considered here~\cite{parameters_spinV2}, four distinct rotating-wave solutions coexist in the relevant control region. Two isolated coincidences of their complex spectral values occur at $\zeta_A$ and $\zeta_B$, involving branches $(3,4)$ and $(2,4)$, respectively. Continuing the four solutions along common-base loops enclosing these coincidences yields
\begin{equation}
w_{34}(A)=+1,\qquad w_{24}(B)=+1.
\label{eq:vcsel_winding}
\end{equation}
Both operations are pure braids: each stationary branch returns to its initial label, while the complex spectral trajectories retain nontrivial winding. The reduced stationary-state Jacobian remains nonsingular on all four continued branches along both control loops, excluding fold- or cusp-induced branch switching as the origin of the extracted spectral braids (Appendix~\ref{append:spin_dynamics}). We note that the stationary braids also persist for unpolarized injection ($P_J=0$). 

\begin{figure}[tb]
    \centering
    \includegraphics[width=0.5\textwidth]{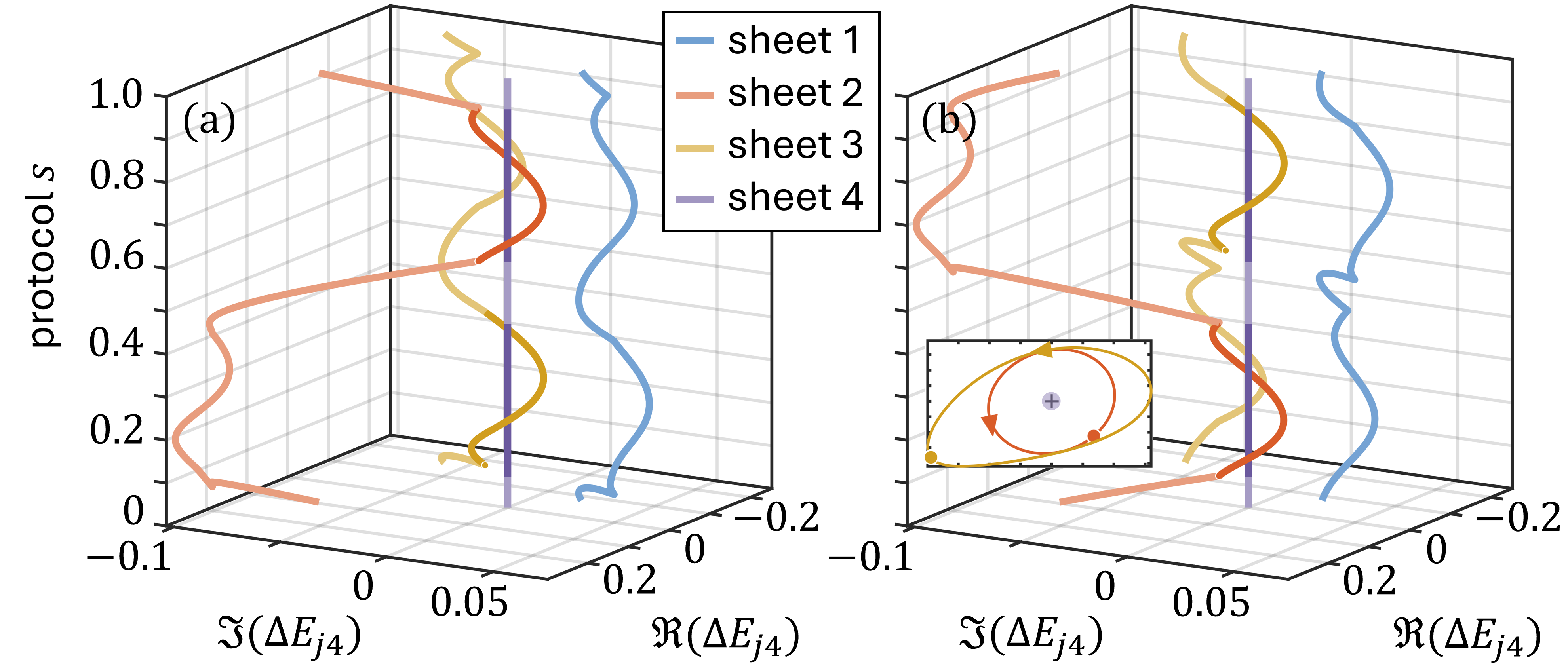}
    \caption{\textbf{Non-Abelian spectral braiding in a spin-VCSEL laser model.} (a,b) Relative complex spectral worldlines of four continuously tracked stationary branches under successive protocols $AB$ and $BA$, with $\Delta E_{j4}=E_j-E_4$. The inset in (b) shows the oriented spectral gaps, yielding $w_{34}(A)=+1$ and $w_{24}(B)=+1$. The inequivalent pure-braid compositions demonstrate non-Abelian spectral topology in a self-consistent two-polarization laser model.}
    \label{fig:vcsel}
\end{figure}

For the chosen spectral projection and initial strand ordering, direct braid extraction yields $A=\sigma_2^{-1}\sigma_1^2\sigma_2=\sigma_1\sigma_2^2\sigma_1^{-1}$ and $B=\sigma_3^2$, with $AB\neq BA$. Since $\sigma_1$ commutes with $\sigma_3$, simultaneous conjugation by $Q=\sigma_1$ gives $Q^{-1}AQ=\sigma_2^2$ and $Q^{-1}BQ=\sigma_3^2$. Consequently, the spin-VCSEL braids generate a subgroup conjugate within $B_4$:
\begin{equation}
    G=\langle\sigma_2^2,\sigma_3^2\rangle\cong F_2\subset P_4\subset B_4.
\end{equation}
Thus, the spin-VCSEL model realizes the same non-Abelian free-group braid structure as the minimal model. The algebraic noncommutativity of these generators is verified in Appendix~\ref{append:D}. The inequivalent operation sequences are illustrated by the relative complex spectral worldlines in Fig.~\ref{fig:vcsel}. 

Having established the non-Abelian spectral braids of the stationary spin-VCSEL solutions, we now turn to their dynamical accessibility. To demonstrate controlled dynamical traversal of all four nonlinear spectral branches we introduce external prescribed, branch-selective polarization stabilization. The control vanishes on each targeted stationary solution and leaves the corresponding complex optical eigenvalue unchanged, while enabling stable traversal. Rotating-frame stability analysis and direct integration of the coupled field-carrier equations confirm accurate tracking (Appendix~\ref{append:spin_dynamics}). These results establish controlled dynamical access to the stationary branches underlying the spectral braids shown in Fig.~\ref{fig:vcsel}.

We note that moving beyond the specific systems investigated here, the dynamical stability and accessibility of nonlinear stationary branches depend on the specific physical system, its dimensionality, and the available control mechanisms. While these aspects must be addressed individually for each realization, they do not determine the underlying stationary spectral braid topology. In that context, the spin-VCSEL model example is used here to demonstrate one possible route to dynamically accessing the relevant branches, including intrinsically unstable ones, without altering their stationary spectral values.

{\bf Conclusion -} We have demonstrated that nonlinear self-consistency enables non-Abelian spectral braiding in a system with only two physical modes. Four stationary spectral branches support noncommuting pure braids around isolated complex-eigenvalue coincidences, without exceptional-point-mediated coalescence or net branch permutations. Beyond this mechanism, we have shown that branch-permuting operations can redirect spectral winding between different stationary branches, enlarging the accessible pure-braid subgroup while restoring the original branch configuration. We establish these results in a minimal nonlinear model and demonstrate non-Abelian pure braiding in a spin-VCSEL model. In the spin-VCSEL model, varying the effective optical anisotropies traces the stationary spectral braids. Time-dependent simulations show that an additional polarization control, prescribed separately for each target branch, enables the field to follow that branch along the loop.

More broadly, these results suggest a design principle for nonlinear spectral topology: engineering the multiplicity and connectivity of self-consistent stationary solutions can provide topological structures beyond the mode-count restrictions of linear systems. Extending this approach to higher-dimensional fields or introducing higher-order nonlinearities in two-mode systems could enlarge both the stationary solution space and the range of accessible spectral topologies. Nonlinear self-consistency thus offers a resource for topological design, with spectral braiding providing one concrete realization. \\

{\bf Acknowledgments -} The authors gratefully acknowledge financial support by the Deutsche Forschungsgemeinschaft {(DFG, German Research Foundation) - 548332436}. \\

{\bf Use of generative AI -} The authors used generative AI to assist with manuscript editing and exploratory numerical checks. The authors reviewed the output and take responsibility for the final manuscript.

\appendix
\section{Stationary-state regularity}\label{append:A}
Here, we establish the local regularity criterion for the nonlinear stationary solutions and verify the numerical continuity of the spectral branches used in the braid construction. Consider the nonlinear stationary equation
\[
F(r,r^*;\lambda,\lambda^*)=0,
\]
where \(r=x+iy\) and \(\lambda=u+iv\). Because the equation is generally non-holomorphic, we treat it as a system of two real equations,
\[
\mathbf f(x,y;u,v)=
\begin{pmatrix}
\Re F\\
\Im F
\end{pmatrix}
=\mathbf 0.
\]
Its stationary-state Jacobian is
\[
J_r=
\frac{\partial(\Re F,\Im F)}
{\partial(x,y)}
=
\begin{pmatrix}
\partial_x\Re F&
\partial_y\Re F\\
\partial_x\Im F&
\partial_y\Im F
\end{pmatrix}.
\]

If \(\det J_r\neq0\) at a stationary solution, the real implicit-function theorem guarantees that \(r\) is a unique continuously differentiable function of \((u,v)\) in a neighborhood of that solution. The spectral branch \(E(r,\lambda)\) is consequently locally smooth, provided the model coefficients are smooth.

The smallest singular value, \(\sigma_{\min}(J_r)\), provides a numerical measure of proximity to a singular stationary equation. A vanishing value indicates failure of the nonsingularity condition and may signal a fold or another stationary-state bifurcation. Conversely, a nonzero value establishes local regularity but does not, by itself, establish dynamical stability.

We evaluate $\sigma_{\min}(J_r)$ on all four stationary branches along the complete control loops and find no singularities on the sampled trajectories. Additionally, upon shrinking the enclosing circles toward the spectral coincidences, the minimum singular values converge to $1.288$ ($A$) and $0.319$ ($B$). These strictly positive limits provide numerical evidence that the stationary states remain regular at the coincidences and the observed braiding is not an artificial result of state transfer passing a singularity on the lollipop.

\section{Non-coalescence of nonlinear eigenstates}~\label{append:B}
In the following we quantify the separation of nonlinear eigenstates at the spectral coincidences to distinguish them from exceptional-point-mediated state coalescence. For normalized two-component states \(\psi_i\) and \(\psi_j\), we define the gauge-invariant projective distance
\[
d_{\mathrm{proj}}(\psi_i,\psi_j)
=\sqrt{1-|\psi_i^\dagger\psi_j|^2}.
\]
This distance vanishes if and only if the two states differ by an overall complex phase.

At the spectral coincidences, the participating complex eigenvalues satisfy $E_1(\lambda_A)=E_4(\lambda_A)$ and $E_2(\lambda_B)=E_4(\lambda_B)$, while the corresponding normalized stationary states remain distinct
\[
\min_{\lambda\in A}d_{\mathrm{proj}}(\psi_1,\psi_4)
\simeq0.925,\qquad
\min_{\lambda\in B}d_{\mathrm{proj}}(\psi_2,\psi_4)
\simeq0.581.
\]
The participating nonlinear eigenstates therefore remain clearly separated even in the immediate vicinity of the spectral coincidences. Together with the stationary-state regularity analysis in Appendix~\ref{append:A}, this confirms that the observed spectral winding does not involve singularity-mediated coalescence of the nonlinear stationary solutions.

\section{Jacobian of the complex-energy gap}\label{append:C}
We evaluate the complex-energy-gap Jacobian to establish that the spectral coincidences are isolated and transverse, and to determine the orientation of their local spectral winding. Let
\[
g_{ij}(u,v)=E_i(u,v)-E_j(u,v)
=g_R(u,v)+ig_I(u,v).
\]
At an eigenvalue coincidence \((u_c,v_c)\), both real components vanish. Define the energy-gap Jacobian
\[
J_{\Delta E}=
\begin{pmatrix}
\partial_u g_R&\partial_v g_R\\
\partial_u g_I&\partial_v g_I
\end{pmatrix}_{(u_c,v_c)}.
\]
For a smooth gap map, its local expansion is
\[
\begin{pmatrix}
g_R\\g_I
\end{pmatrix}
=
J_{\Delta E}
\begin{pmatrix}
u-u_c\\v-v_c
\end{pmatrix}
+O(|\lambda-\lambda_c|^2).
\]
If \(\det J_{\Delta E}\neq0\), the inverse-function theorem implies that the zero is isolated and the gap map is locally invertible. A sufficiently small counterclockwise control circle,
\[
\lambda(\theta)=\lambda_c+\rho e^{i\theta},
\qquad 0\leq\theta\leq2\pi,
\]
is mapped, to leading order, onto an ellipse centered at the complex-gap origin.

The ellipse's semiaxis lengths are proportional to the singular values of \(J_{\Delta E}\), while the sign of its determinant determines whether the image is traversed counterclockwise or clockwise. Consequently,
\[
w_{ij}=
\frac{1}{2\pi}\oint d\arg g_{ij}
=\operatorname{sgn}(\det J_{\Delta E})
\]
for sufficiently small counterclockwise circles enclosing an isolated transverse zero. Numerically, we obtain
\[
\det J_{\Delta E}|_A\simeq+0.08,
\qquad
\det J_{\Delta E}|_B\simeq-2.48.
\]
These values predict \(w_{14}(A)=+1\) and \(w_{24}(B)=-1\), in agreement with the winding numbers extracted from the continued spectral trajectories discussed in the main text. At coincidence \(B\), the singular values are approximately \(4.99\) and \(0.496\), giving an anisotropy ratio of $10.1$ and explaining the strongly elongated local gap trajectory shown in Fig.~\ref{fig:braids}(b).

The energy-gap Jacobian $J_{\Delta E}$ and the stationary-state Jacobian $J_r$ characterize distinct properties of the nonlinear spectral problem. While $J_r$ determines the local regularity of each self-consistent stationary solution (Appendix~\ref{append:A}), $J_{\Delta E}$ characterizes the transversality and winding orientation of a coincidence between their complex eigenvalues. Consequently, a transverse spectral coincidence can occur between distinct, locally regular nonlinear states without exceptional-point-like coalescence. The resulting nonzero spectral-gap winding is compatible with trivial endpoint permutations and therefore with nontrivial pure braiding.

\section{Numerical protocols and braid verification}
\label{append:D}

The spectral branches are obtained by numerical continuation of the nonlinear stationary solutions, preserving their identities through the stationary-state coordinates rather than sorting the instantaneous complex eigenvalues. Each braid generator is defined by a counterclockwise lollipop path consisting of a straight stem from a common base point $\lambda_0$ to a circle of radius $R$ around the selected coincidence $\lambda_c$, one complete circular traversal, and the reversed stem. The stem meets the circle at $\lambda_c+R(\lambda_0-\lambda_c)/|\lambda_0-\lambda_c|$. The resulting paths have a common base configuration, allowing their braid words to be composed directly.

For the minimal model, the coincidences are $\lambda_A=-3.910-8.942i$ and $\lambda_B=-0.790-1.707i$, with $\lambda_0=(\lambda_A+\lambda_B)/2$. The lollipop radius is $R=0.1$, with 605 stem samples and 1205 circular samples, yielding 2413 points per loop. The braid projection uses $\phi=0.173$, with initial projected strand ordering $(3,2,4,1)$. The minimum sampled pairwise spectral gaps are $1.41\times10^{-2}$ for $A$ and $4.60\times10^{-2}$ for $B$, and the maximum complex-spectral endpoint-return error is $1.14\times10^{-14}$. The braid words remain unchanged under refinement of the path discretization and variation of the enclosing-circle radius within the tested range of $~10^{-1}$ to $~10^{-7}$.

For the spin-VCSEL model, the two spectral coincidences and common base point are
\begin{align}
\zeta_A &\approx
-0.0142+0.163i,\\
\zeta_B &\approx
-0.101+0.219i,\\
\zeta_0 &=
\frac{\zeta_A+\zeta_B}{2}
\approx -0.058+0.191i.
\end{align}
At $\zeta_0$, the four stationary solutions of Eqs.~\eqref{eq:vcsel_F} and \eqref{eq:vcsel_I} are given in Table~\ref{tab:spin_roots}. The sheet labels are assigned by increasing $\Re r$ at the common base point and are preserved by continuation along both loops.

\begin{table}[t]
\caption{Four stationary spin-VCSEL solutions at the common base point $\zeta_0$. The roots are ordered by increasing $\operatorname{Re}r_j$.}
\label{tab:spin_roots}
\centering
\begin{ruledtabular}
\begin{tabular}{cccc}
$j$ & $r_j=a_{-,j}/a_{+,j}$ & $I_j$ & $E_j$ \\
\hline
1 & $-1.047+7.068i$ & $1.179$
  & $-0.209+0.447i$ \\
2 & $-0.517-0.185i$ & $1.197$
  & $-0.035+0.357i$ \\
3 & $-0.187+0.669i$ & $1.171$
  & $-0.293+0.367i$ \\
4 & $0.507+0.004i$ & $1.188$
  & $-0.129+0.428i$
\end{tabular}
\end{ruledtabular}
\end{table}

The stationary residual norms at these solutions are below $5\times10^{-12}$. The stationary braid extraction uses 80 discretization intervals per stem and 560 points on each circle, with projection angle $\phi=0.173$. The initial projected sheet ordering is $(3,2,4,1)$. Each branch-selective dynamical traversal is parametrized over a time interval $T$ in units of $1/\kappa$. Continuation around the loops with radius $R=0.008$ yields $w_{34}(A)=+1$ and $w_{24}(B)=+1$.

The Artin words are extracted from the continuously tracked complex spectral trajectories using $z_j=e^{-i\phi}E_j=x_j+iy_j$. At each crossing of adjacent projected strands $a$ and $b$, we assign $\epsilon=-\operatorname{sgn}[(y_a-y_b)(\Delta x_a-\Delta x_b)]$, such that a counterclockwise full rotation of a two-strand spectral gap corresponds to $\sigma_i^2$. With this common convention, the minimal model yields $A=\sigma_3^2$ and $B=\sigma_2^{-2}$, while the spin-VCSEL model yields $A=\sigma_1\sigma_2^2\sigma_1^{-1}$ and $B=\sigma_3^2$. Direct extraction of the combined protocols agrees with composition of the individual words. The $A$ and $B$ loops in both models have trivial endpoint permutations.

In both models, the extracted braid operations involve squares of two adjacent Artin generators, with opposite orientations allowed. Replacing a subgroup generator by its inverse leaves the generated subgroup unchanged, while relabeling the active strand positions identifies the corresponding three-strand braid subgroups. Thus, both realizations have the same abstract group structure
\begin{equation}
G=\langle \sigma_2^2,\sigma_3^2\rangle\subset B_4.
\end{equation}
The three adjacent strand positions $(2,3,4)$ generate a subgroup isomorphic to $B_3$. To verify noncommutativity, we use the standard representation $\rho: B_3\to\mathrm{SL}(2,\mathbb Z)$ given in Ref.~\cite{TubaWenzl2001}. The generators $\sigma_1$ and $\sigma_2$ of that reference correspond to $\sigma_2$ and $\sigma_3$ in our four-strand notation, respectively. Thus,
\begin{align}
\rho(\sigma_2)=
\begin{pmatrix}1&1\\0&1\end{pmatrix},
\qquad
\rho(\sigma_3)=
\begin{pmatrix}1&0\\-1&1\end{pmatrix}.
\end{align}
For the subgroup generators $X=\sigma_2^2$ and $Y=\sigma_3^2$, we obtain
\begin{align}
\rho(XY)=
\begin{pmatrix}-3&2\\-2&1\end{pmatrix},
\qquad
\rho(YX)=
\begin{pmatrix}1&2\\-2&-3\end{pmatrix}.
\end{align}
Since $\rho(XY)\neq\rho(YX)$, the subgroup is non-Abelian. Moreover, the subgroup generated by the squares of two adjacent Artin generators is free of rank two, as follows from Ref.~\cite{Sanov1947}. Hence, $G=\langle \sigma_2^2,\sigma_3^2\rangle\cong F_2$. This establishes the common non-Abelian algebraic structure underlying both physical realizations. The distinction concerns based braid compositions; conjugate products have equivalent braid closures.

In the context of branch permutation and redirection of a spectral winding, for the minimal model, we construct a third loop $C$ at the same parameter values and common base point $\lambda_0$ as $A$ and $B$. The loop follows a straight stem from $\lambda_0$ to $-5i$, makes one counterclockwise circuit of $|\lambda|=5$, and returns along the reversed stem. With the minimal-model projection angle $\phi=0.173$ and initial strand ordering $(3,2,4,1)$, the extracted Artin word is $C=\sigma_1$. The loop exchanges branches $2$ and $3$ and fixes branches $1$ and $4$. The minimum sampled pairwise spectral gap and minimum sampled singular value of the stationary-state Jacobian along $C$ are $0.841$ and $0.160$, respectively. After traversing $C$, the strand that started on branch $3$ occupies the base-point state labeled $2$, while branch $4$ is fixed. The reversed $B$ loop therefore gives a positive winding between the strands that started on branches $3$ and $4$, since $w_{24}(B)=-1$. Traversing $C$ in reverse then restores all initial branch labels. Direct continuation of the complete sequence, in the traversal order $CB^{-1}C^{-1}$, gives $w_{34}=+1$ and zero winding on every other pair at both sampling resolutions. Pairwise windings add under concatenation of pure braids. Since the only nonzero entries for $A$ and $B$ are $w_{14}(A)=+1$ and $w_{24}(B)=-1$, every word in $A^{\pm1}$ and $B^{\pm1}$ has $w_{34}=0$.

\section{{Phase-dependent nonlinearity in the spin-flip model}}
\label{append:nonlinearity_chi}

Here, we provide additional details on the extended spin-flip model used in the present work. Namely, we demonstrate that the gain medium of spin-polarized laser with linear gain anisotropy allows the phase-dependent nonlinearity of the type $A^*_+A_-$ and $A^*_-A_+$, and thus is contained in conventional spin-flip model with linear gain anisotropy. Without loss of generality, we consider the case of a spin-laser with class-A dynamics, for which the carrier dynamics can be adiabatically eliminated. This can correspond to spin-VECSEL with long external cavity, leading to photon lifetimes orders of magnitude larger than carrier lifetimes. Equivalent analysis applies to class-B lasers such as spin-VCSELs, however, in this case it is not {straightforward} to demonstrate the presence of phase-dependent nonlinearity analytically.

Using the carrier part of conventional spin-flip model with linear gain anisotropy \cite{drong2021spin}, $i.e.$ Eq.~(\ref{eq:carriers}) in stationary regime, we find the approximate steady-state solutions for total carrier concentration $N$ and spin imbalance $m$ as
\begin{align}
N\approx\frac{N_0}{1+G_0I+g_0I_{int}},
\qquad
m\approx \frac{\gamma_c}{\gamma_s}P_J N_0,
\end{align}
which holds when intensity contrast $\Delta I=I_+-I_-$ is much smaller than total intensity $I=I_++I_-$ and when $\gamma_s>>\gamma_c$, which is the case in most of semiconductor gain media. Additionally, when the laser operates not far above the first threshold (pump rate at which the first mode starts lasing) and modal intensities are low, we can reduce the spin-flip model to Lamb's third-order theory \cite{SargentScullyLamb}, which is mathematically equivalent to performing the following Taylor expansion:
\begin{equation}
N\approx N_0\,(1-G_0I-g_0I_{int}). 
\label{eq:N_taylor}
\end{equation}
The derived approximate expressions for $N$ and $m$ are then plugged into coupled-mode equations for fields without extensions, $i.e.$ Eq.~(\ref{eq:vcsel_field}) with $\chi_{\pm}=\zeta= \eta=k_{pol}=0$. As shown below, the phase-dependent nonlinearity appears due to a term corresponding to linear gain anisotropy. It means that $N$ from Eq.~(\ref{eq:N_taylor}) is plugged into
\begin{equation}
\begin{split}
\dot A_+&=...-\kappa(1-i\alpha_H)\,g_0\,NA_-,\\
\dot A_-&=...-\kappa(1-i\alpha_H)\,g_0\,NA_+,
\end{split}
\label{eq:sfm_lgd}
\end{equation}
where only relevant terms related to linear gain anisotropy are shown, for simplicity. Using the definition of $I_{int}=A^*_+A_-+A^*_-A_+$, we obtain
\begin{equation}
\begin{split}
\dot A_+&\approx...-2\kappa(1-i\alpha_H)\,g^2_0\,N_0\,(A^*_+A_-)A_-,\\
\dot A_-&\approx...-2\kappa(1-i\alpha_H)\,g^2_0\,N_0\,(A^*_-A_+)A_+.
\end{split}
\label{eq:sfm_nonlinearity}
\end{equation}
With respect to notation used in the manuscript, we can now define the nonlinearity {coefficients} $\chi_{\pm}$ as
\begin{equation}
\chi_{\pm}=\frac{g^2_0}{2}\,N_0,
\label{eq:chi_pm_derived}
\end{equation}
which shows that in the given basis of circular polarizations such type of nonlinearity requires the linear gain anisotropy. Note that our calculation leads also to several terms containing phase-insensitive third-order nonlinearities, such as $|A_{\pm}|^2$. Moreover, Eq.~(\ref{eq:chi_pm_derived}) predicts $\chi_+=\chi_-$, which is not in direct correspondence with our numerical examples, as the braiding requires $\chi_+\neq\chi_-$. To make the constants $\chi_{\pm}$ unequal, the cavity can be designed in such a way, that decay rates are polarization depended (circular dichroism): $\kappa\rightarrow\kappa_{\pm}$, which would directly give $\kappa_+\neq\kappa_-$ and consequently $\chi_+\neq\chi_-$.

\section{List of symbols used in spin-VCSEL model}
\label{append:sfm_parameters}

Table~\ref{tab:sfm_parameters} contains all variables and parameters used in the modified spin-flip model describing spin-VCSEL dynamics together with their definitions. The parameter values used in the main part of the manuscript are given in Ref.~[41].

\begin{table}[t]
\caption{List of symbols used in modified spin-flip model of spin-VCSEL and their definitions. The  parameter values used are provided in Ref.~[41].}
\label{tab:sfm_parameters}
\centering
\begin{tabular}{ c | c }
\hline 
\hline
Symbol & Definition  \\
\hline
\hline
$A_{\pm}$ & Amplitudes of circularly-polarized field components \\
$I$ & Total optical intensity  \\
$\Delta I$ & Intensity contrast  \\
$I_{\rm int}$ & Cross-polarization intensity term \\
$I_{*}$ & Target intensity \\
$N$ & Normalized total carrier density  \\
$m$ & Normalized spin imbalance  \\
$N_0$ & Normalized unsaturated carrier density  \\
$P_J$ & Degree of pump spin polarization \\
$\kappa$ & Cavity decay rate  \\
$\gamma_c$ & Carrier relaxation rate  \\
$\gamma_s$ & Spin-flip rate  \\
$\alpha_H$ & Henry-Lax's phase-amplitude coupling factor \\
$G_0$ & Diagonal normalized gain coefficient \\
$g_0$ & Off-diagonal normalized gain coefficient \\
$\gamma$ & Static component of complex anisotropy rate \\
$\zeta$ & {Tuning} component of complex anisotropy rate \\
$\chi_{\pm}$ & Coefficients of phase-dependent nonlinearity \\
$\eta$ & Strength of restoring force \\
$k_{\mathrm{pol}}$ & Polarization-control coefficient \\
$P_\perp$ & Polarization-control projector \\
\hline
\hline
\end{tabular}
\end{table}

\section{Controlled dynamical traversal of spin-VCSEL branches}
\label{append:spin_dynamics}

To assess the dynamical accessibility of the stationary spectral branches, we integrate the full coupled optical-field and carrier-rate equations along the same common-base control loops used for the spectral braid extraction. The transverse polarization-stabilization term is defined by
\begin{equation}
P_\perp(t)=\mathbb I-\mathbf u_{\rm tar}(t)\mathbf u_{\rm tar}^\dagger(t),
\qquad
\mathbf u_{\rm tar}(t)=
\frac{(1,r_{\rm tar}(t))^T}{\sqrt{1+|r_{\rm tar}(t)|^2}},
\end{equation}
where $r_{\rm tar}(t)$ is the externally prescribed stationary polarization of the selected branch. Since $P_\perp\mathbf u_{\rm tar}=0$, the stabilization term does not modify the targeted stationary solution or its complex optical eigenvalue. Each branch is tracked with its own prescribed target polarization; the stabilization term preserves that targeted stationary solution, without requiring the other branches to remain stationary solutions of the same controlled system.

Linear stability is evaluated from the full field-carrier Jacobian in the rotating frame, excluding the neutral global-phase mode. Without stabilization, three of the four branches exhibit positive growth rates along portions of the paths. For $k_{\mathrm{pol}}=0.8$, the largest non-phase growth rate remains negative for all four branches at the sampled points along both loops. 

We quantify dynamical tracking through the projective polarization distance between the evolving normalized field and the instantaneous target state, together with the relative intensity deviation. At traversal time $T=8000$ (in units of $1/\kappa$), the maximum projective polarization error across all four branches and both loops is $< 0.223\%$, while the maximum relative intensity error is $<0.008\%$. Both errors decrease systematically with increasing traversal time. By contrast, uncontrolled trajectories on unstable branches exhibit polarization deviations approaching $99\%$. The complex control parameter and the prescribed target polarization ratio are linearly interpolated between successive samples and over the total traversal time.

These results demonstrate that the non-Abelian stationary spectral branches can be traversed dynamically under externally prescribed branch-selective polarization control, without modifying the targeted stationary spectral values.

To exclude fold- or cusp-induced branch singularities along the spin-VCSEL braid paths, we evaluate the reduced stationary-state Jacobian
\begin{equation}
J_{\mathrm{stat}}=
\frac{\partial\bigl(\Re F_{\mathrm{VCSEL}},\Im F_{\mathrm{VCSEL}},
\Re E-\eta(I-I_*)\bigr)}
{\partial(\Re r,\Im r,I)},
\end{equation}
with the carrier variables eliminated through their stationary equations. For all four branches along both complete lollipop loops, the minimum sampled singular values are $0.107$ ($A$) and $0.147$ ($B$). These values are unchanged to the displayed precision under refinement of the finite-difference step. The denominator arising from stationary carrier
elimination is
\begin{equation}
Q=(1+C_{\mathrm{sat}})(s+C_{\mathrm{sat}})-D_c^2,
\end{equation}
where
\begin{equation}
C_{\mathrm{sat}}=G_0 I+g_0 I S_x,
\qquad
D_c=G_0 I S_z.
\end{equation}
The carrier-elimination denominator also remains nonsingular, with $\min|Q|=46.16$ ($A$) and $46.21$ ($B$). The stationary residuals remain below $5.2\times10^{-12}$, and the branches remain projectively separated throughout both paths. These checks exclude stationary-state singularities as the numerical origin of the observed spectral winding.

\bibliography{references_without_dois}

@book{parameters_2mode,
  title = {$\alpha=2.5$, $\beta=1.75$, $\delta=0.75$, $\gamma = 0.9$, $q=0.05\mathrm{exp}(3i\pi/5)$.}
}

@book{parameters_spinV2,
  title = {$D=0.06$, $\alpha_\mathrm{H}=2.25$, $s=\gamma_s/\gamma_c=21$, $\gamma_\mathrm{c}=1/300$, $\gamma_\mathrm{s}=21/300$, $P_\mathrm{J}=0.2$, $N_0= 1.8/G_0$, $\chi_+=0.075+0.05i$, $\chi_-=0.017i$, $\gamma=0.15 - 0.37i$, $I_*=1.2$, $\eta=10$, $k_\mathrm{pol}=0.8$.}
}

@article{Kwong2026,
  author = {Kwong, Nai-Hang and Wingenbach, Jan and Ares, Laura and Sperling, Jan and Ma, Xuekai and Schumacher, Stefan and Binder, Rolf},
  title = {Universal topology of exceptional points in nonlinear non-{H}ermitian systems},
  journal = {Nat. Commun.},
  year = {2026},
  month = {May},
  day = {20},
  volume = {17},
  number = {1},
  pages = {7051},
  issn = {2041-1723}
}

@article{TubaWenzl2001,
  author = {Tuba, Imre and Wenzl, Hans},
  title = {Representations of the braid group {B3} and of {SL(2,Z)}},
  journal = {Pacific J. Math.},
  volume = {197},
  number = {2},
  pages = {491--510},
  year = {2001}
}

@article{GraefeLiverani2013,
  author  = {Graefe, Eva-Maria and Liverani, Chiara},
  title   = {Mean-field approximation for a {Bose-Hubbard} dimer
             with complex interaction strength},
  journal = {J. Phys. A: Math. Theor.},
  volume  = {46},
  number  = {45},
  pages   = {455201},
  year    = {2013}
}

@article{DastEtAl2013,
  author  = {Dast, Dennis and Haag, Daniel and Cartarius, Holger
             and Main, J{\"o}rg and Wunner, G{\"u}nter},
  title   = {Eigenvalue structure of a {Bose-Einstein} condensate
             in a {$\mathcal{PT}$}-symmetric double well},
  journal = {J. Phys. A: Math. Theor.},
  volume  = {46},
  number  = {37},
  pages   = {375301},
  year    = {2013}
}

@article{HuZhao2021,
  title = {Knots and non-{H}ermitian {B}loch bands},
  author = {Hu, Haiping and Zhao, Erhai},
  journal = {Phys. Rev. Lett.},
  volume = {126},
  number = {1},
  pages = {010401},
  numpages = {8},
  year = {2021},
  month = {Jan},
  publisher = {American Physical Society}
}

@article{Wang2021,
  author = {Wang, Kai and Dutt, Avik and Wojcik, Charles C. and Fan, Shanhui},
  title = {Topological complex-energy braiding of non-{H}ermitian bands},
  journal = {Nature},
  year = {2021},
  month = {Oct},
  day = {01},
  volume = {598},
  number = {7879},
  pages = {59--64},
  issn = {1476-4687}
}

@article{Patil2022,
  author = {Patil, Yogesh S. S. and H{\"o}ller, Judith and Henry, Parker A. and Guria, Chitres and Zhang, Yiming and Jiang, Luyao and Kralj, Nenad and Read, Nicholas and Harris, Jack G. E.},
  title = {Measuring the knot of non-{H}ermitian degeneracies and non-commuting braids},
  journal = {Nature},
  year = {2022},
  month = {Jul},
  day = {01},
  volume = {607},
  number = {7918},
  pages = {271--275},
  issn = {1476-4687}
}

@article{PhysRevA.52.1728,
  title = {Light-polarization dynamics in surface-emitting semiconductor lasers},
  author = {San Miguel, M. and Feng, Q. and Moloney, J. V.},
  journal = {Phys. Rev. A},
  volume = {52},
  number = {2},
  pages = {1728--1739},
  numpages = {0},
  year = {1995},
  month = {Aug},
  publisher = {American Physical Society}
}

@article{Sanov1947,
  author = {Sanov, I. N.},
  title = {A property of a representation of a free group},
  journal = {Dokl. Akad. Nauk SSSR},
  volume = {57},
  pages = {657--659},
  year = {1947}
}

@article{PhysRevLett.120.146402,
  title = {Topological band theory for non-{H}ermitian {H}amiltonians},
  author = {Shen, Huitao and Zhen, Bo and Fu, Liang},
  journal = {Phys. Rev. Lett.},
  volume = {120},
  number = {14},
  pages = {146402},
  numpages = {6},
  year = {2018},
  month = {Apr},
  publisher = {American Physical Society}
}

@article{Zhong2018,
  author = {Zhong, Qi and Khajavikhan, Mercedeh and Christodoulides, Demetrios N. and El-Ganainy, Ramy},
  title = {Winding around non-{H}ermitian singularities},
  journal = {Nat. Commun.},
  year = {2018},
  month = {Nov},
  day = {15},
  volume = {9},
  number = {1},
  pages = {4808},
  issn = {2041-1723}
}

@article{Artin1947,
  author = {Artin, E.},
  title = {Theory of braids},
  journal = {Ann. Math.},
  year = {1947},
  month = {Jan},
  publisher = {[Annals of Mathematics, Trustees of Princeton University on Behalf of the Annals of Mathematics, Mathematics Department, Princeton University]},
  volume = {48},
  number = {1},
  pages = {101--126},
}

@article{PhysRevB.103.155129,
  title = {Homotopical characterization of non-{H}ermitian band structures},
  author = {Li, Zhi and Mong, Roger S. K.},
  journal = {Phys. Rev. B},
  volume = {103},
  number = {15},
  pages = {155129},
  numpages = {11},
  year = {2021},
  month = {Apr},
  publisher = {American Physical Society}
}

@article{PhysRevLett.130.157201,
  title = {Exceptional non-{A}belian topology in multiband non-{H}ermitian systems},
  author = {Guo, Cui-Xian and Chen, Shu and Ding, Kun and Hu, Haiping},
  journal = {Phys. Rev. Lett.},
  volume = {130},
  number = {15},
  pages = {157201},
  numpages = {7},
  year = {2023},
  month = {Apr},
  publisher = {American Physical Society}
}

@article{RevModPhys.93.015005,
  title = {Exceptional topology of non-{H}ermitian systems},
  author = {Bergholtz, Emil J. and Budich, Jan Carl and Kunst, Flore K.},
  journal = {Rev. Mod. Phys.},
  volume = {93},
  number = {1},
  pages = {015005},
  numpages = {31},
  year = {2021},
  month = {Feb},
  publisher = {American Physical Society}
}

@article{Guria2024,
  author = {Guria, Chitres and Zhong, Qi and Ozdemir, Sahin Kaya and Patil, Yogesh S. S. and El-Ganainy, Ramy and Harris, Jack Gwynne Emmet},
  title = {Resolving the topology of encircling multiple exceptional points},
  journal = {Nat. Commun.},
  year = {2024},
  month = {Feb},
  day = {14},
  volume = {15},
  number = {1},
  pages = {1369},
  issn = {2041-1723}
}

@article{Zhang2022,
  author = {Zhang, Xu-Lin and Yu, Feng and Chen, Ze-Guo and Tian, Zhen-Nan and Chen, Qi-Dai and Sun, Hong-Bo and Ma, Guancong},
  title = {Non-{A}belian braiding on photonic chips},
  journal = {Nat. Photonics},
  year = {2022},
  month = {May},
  day = {01},
  volume = {16},
  number = {5},
  pages = {390--395},
  issn = {1749-4893}
}

@article{Qiu2023,
  author = {Qiu, Huahui and Zhang, Qicheng and Liu, Tingzhi and Fan, Xiying and Zhang, Fan and Qiu, Chunyin},
  title = {Minimal non-{A}belian nodal braiding in ideal metamaterials},
  journal = {Nat. Commun.},
  year = {2023},
  month = {Mar},
  day = {06},
  volume = {14},
  number = {1},
  pages = {1261},
  issn = {2041-1723}
}

@article{PhysRevB.101.205417,
  title = {Homotopy characterization of non-{H}ermitian {H}amiltonians},
  author = {Wojcik, Charles C. and Sun, Xiao-Qi and Bzdu{\ifmmode \check{s}\else \v{s}\fi{}}ek, Tom{\'a}{\ifmmode \check{s}\else \v{s}\fi{}} and Fan, Shanhui},
  journal = {Phys. Rev. B},
  volume = {101},
  number = {20},
  pages = {205417},
  numpages = {17},
  year = {2020},
  month = {May},
  publisher = {American Physical Society}
}

@article{Mao2026,
  author = {Mao, Wenbo and Zhu, Bofeng and Zhang, Qian and Xu, Weijie and Jia, Di and Meng, Yuan and Wang, Chongwu and Li, Fu and Bae, Sang-Hoon and Wang, Qi Jie and Chong, Y. D. and Yang, Lan},
  title = {Laser mode braiding on a chip},
  journal = {Nat. Phys.},
  year = {2026},
  month = {Aug},
  day = {01},
  volume = {22},
  number = {8},
  pages = {1344--1349},
  issn = {1745-2481}
}

@article{Lindemann2019,
author = {Lindemann, Markus and Xu, Gaofeng and Pusch, Tobias and Michalzik, Rainer and Hofmann, Martin and \ifmmode \check{Z}\else \v{Z}\fi{}uti\'c, Igor and Gerhardt, Nils},
year = {2019},
month = {04},
pages = {1-4},
title = {Ultrafast spin-lasers},
volume = {568},
journal = {Nature}
}

@article{Zutic2020,
author    = {Igor \ifmmode \check{Z}\else \v{Z}\fi{}uti\'c and Gaofeng Xu and Markus Lindemann and Paulo E. {Faria Junior} and Jeongsu Lee and Velimir Labinac and Kristian Stoj{\v{s}}i{\'c} and Guilherme M. Sipahi and Martin R. Hofmann and Nils C. Gerhardt},
title     = {Spin-lasers: Spintronics beyond magnetoresistance},
journal   = {Solid State Communications},
volume    = {316--317},
pages     = {113949},
year      = {2020},
issn      = {0038-1098}
}

@article{drong2023spin,
  title = {Spin vertical-cavity surface-emitting lasers with linear gain anisotropy: prediction of exceptional points and nontrivial dynamical regimes},
  author = {Drong, Mariusz and Pe{\v{r}}ina Jr, Jan and F{\"o}rd{\"o}s, Tibor and Jaffr{\`e}s, Henri Y and Postava, Kamil and Drouhin, Henri-Jean},
  journal = {Phys. Rev. A},
  volume = {107},
  number = {3},
  pages = {033509},
  year = {2023},
  publisher = {APS}
}

@article{drong2021spin,
  title = {Spin-{VCSEL}s with local optical anisotropies: toward terahertz polarization modulation},
  author = {Drong, Mariusz and F{\"o}rd{\"o}s, Tibor and Jaffres, Henri Y and Pe{\v{r}}ina Jr, J and Postava, Kamil and Ciompa, P{\v{r}}emysl and Pi{\v{s}}tora, Jarom{\'\i}r and Drouhin, H-J},
  journal = {Phys. Rev. Appl.},
  volume = {15},
  number = {1},
  pages = {014041},
  year = {2021},
  publisher = {APS}
}

@book{SargentScullyLamb,
  title = {Laser physics},
  author = {Sargent, Murray and Scully, Marlan O. and Lamb, Willis E.},
  publisher = {London: Addison-Wesley},
  year = {1974},
  type = {Book},
  subjects = { Quantum optics; Lasers }
}

@incollection{boyd2019nonlinear,
  title = {Nonlinear optics},
  author = {Boyd, Robert W},
  booktitle = {Handbook of Laser Technology and Applications (Three-Volume Set)},
  pages = {180--202},
  year = {2019},
  publisher = {CRC Press}
}

@article{wingenbach2024manipulating,
  title = {Manipulating spectral topology and exceptional points by nonlinearity in non-{H}ermitian polariton systems},
  author = {Wingenbach, Jan and Schumacher, Stefan and Ma, Xuekai},
  journal = {Phys. Rev. Res.},
  volume = {6},
  number = {1},
  pages = {013148},
  year = {2024},
  publisher = {APS}
}

@article{konotop2016nonlinear,
  title = {Nonlinear waves in {PT}-symmetric systems},
  author = {Konotop, Vladimir V and Yang, Jianke and Zezyulin, Dmitry A},
  journal = {Rev. Mod. Phys.},
  volume = {88},
  number = {3},
  pages = {035002},
  year = {2016},
  publisher = {APS}
}

@article{wong2025nonlinear,
  title = {Nonlinear topological photonics: capturing nonlinear dynamics and optical thermodynamics},
  author = {Wong, Stephan and Cerjan, Alexander and Makris, Konstantinos G and Khajavikhan, Mercedeh and Christodoulides, Demetrios and Oh, Sang Soon},
  journal = {ACS Photonics},
  volume = {12},
  number = {5},
  pages = {2291},
  year = {2025}
}

@article{song2025shortcuts,
  title = {Shortcuts to adiabatic non-{A}belian braiding on silicon photonic chips},
  author = {Song, Wange and Liu, Xuanyu and Sun, Jiacheng and You, Oubo and Wu, Shengjie and Chen, Chen and Zhu, Shining and Li, Tao and Zhang, Shuang},
  journal = {Sci. Adv.},
  volume = {11},
  number = {7},
  pages = {eadt7224},
  year = {2025},
  publisher = {American Association for the Advancement of Science}
}

@article{sun2025reconfigurable,
  title = {Reconfigurable non-{A}belian integrated photonics},
  author = {Sun, Shijie and Wang, Xibin and Li, Shangrong and Zhang, Daming and Chen, Qi-Dai and Zhang, Xu-Lin},
  journal = {Nat. Commun.},
  volume = {16},
  number = {1},
  pages = {7089},
  year = {2025},
  publisher = {Nature Publishing Group UK, London}
}

@article{ding2022non,
  title = {Non-{H}ermitian topology and exceptional-point geometries},
  author = {Ding, Kun and Fang, Chen and Ma, Guancong},
  journal = {Nat. Rev. Phys.},
  volume = {4},
  number = {12},
  pages = {745--760},
  year = {2022},
  publisher = {Nature Publishing Group UK, London}
}

@article{Hendriks1999,
  title = {How the carrier momentum influences the polarization properties of a vertical-cavity semiconductor laser},
  author = {Hendriks, R. F. M. and van Exter, M. P. and Woerdman, J. P.},
  journal = {Phys. Rev. A},
  volume = {59},
  number = {1},
  pages = {765--772},
  numpages = {0},
  year = {1999},
  month = {Jan},
  publisher = {American Physical Society}
}

@article{vanExter1998,
  title = {Physical insight into the polarization dynamics of semiconductor vertical-cavity lasers},
  author = {van Exter, M. P. and Hendriks, R. F. M. and Woerdman, J. P.},
  journal = {Phys. Rev. A},
  volume = {57},
  number = {3},
  pages = {2080--2090},
  numpages = {0},
  year = {1998},
  month = {Mar},
  publisher = {American Physical Society}
}

@article{10.1021/acsphotonics.5c02049,
  author = {Wingenbach, Jan and Ares, Laura and Ma, Xuekai and Kwong, Nai H. and Sperling, Jan and Binder, Rolf and Schumacher, Stefan},
  title = {Exceptional rings in nonlinear non-{H}ermitian planar optical microcavities: implementation, signal enhancement, and topology},
  journal = {ACS Photonics},
  volume = {13},
  number = {12},
  pages = {3238--3251},
  year = {2026},
  month = {06},
  issn = {2330-4022}
}

@article{bai2026recent,
  title = {Recent advances in the combination of nonlinearity and exceptional points},
  author = {Bai, Kai and Lin, Chen and Li, Jia-Zheng and Xiao, Meng},
  journal = {Appl. Phys. Rev.},
  volume = {13},
  number = {2},
  year = {2026},
  publisher = {AIP Publishing}
}

@article{PhysRevResearch.7.023132,
  title = {Graph-theoretical approach to the eigenvalue spectrum of perturbed higher-order exceptional points},
  author = {Grom, Daniel and Kullig, Julius and R{\"o}ntgen, Malte and Wiersig, Jan},
  journal = {Phys. Rev. Res.},
  volume = {7},
  number = {2},
  pages = {023132},
  numpages = {21},
  year = {2025},
  month = {May},
  publisher = {American Physical Society}
}

@article{pap2018non,
  title = {Non-{A}belian nature of systems with multiple exceptional points},
  author = {Pap, Eric J and Boer, Dani{\"e}l and Waalkens, Holger},
  journal = {Phys. Rev. A},
  volume = {98},
  pages = {023818},
  year = {2018}
}

@article{franke2026braided,
  title = {Braided module categories from small braidings},
  author = {Franke, Tyler and Runkel, Ingo and Schomerus, Volker},
  journal = {arXiv:2611.16900},
  year = {2026},
}

@article{bid2026non,
  title={Non-{H}ermitian multimode interferometry},
  author={Bid, Subhajyoti and Schomerus, Henning},
  journal={arXiv:2609.29767},
  year={2026}
}

@article{qbr7-dpdr,
  title = {Nonlinearity induced hierarchy of topological singularities},
  author = {Fang, Liang and Xiao, Meng},
  journal = {Phys. Rev. B},
  volume = {114},
  issue = {17},
  pages = {L171103},
  numpages = {8},
  year = {2026},
  month = {Sep},
  publisher = {American Physical Society},
  doi = {10.1103/qbr7-dpdr},
  url = {https://link.aps.org/doi/10.1103/qbr7-dpdr}
}

@article{PhysRevB.109.L041102,
  title = {Braiding topology of symmetry-protected degeneracy points in non-{H}ermitian systems},
  author = {Li, Jia-Zheng and Bai, Kai and Guo, Cheng and Liu, Tian-Rui and Fang, Liang and Wan, Duanduan and Xiao, Meng},
  journal = {Phys. Rev. B},
  volume = {109},
  issue = {4},
  pages = {L041102},
  numpages = {7},
  year = {2024},
  month = {Jan},
  publisher = {American Physical Society},
  doi = {10.1103/PhysRevB.109.L041102},
  url = {https://link.aps.org/doi/10.1103/PhysRevB.109.L041102}
}
\end{document}